\documentclass[letterpaper,twocolumn,10pt]{article}
\usepackage{usenix2019_v3}

\usepackage{tikz}
\usepackage{amsmath}
\usepackage[normalem]{ulem}  
\usepackage{xspace}          
\usepackage{graphicx}        
\usepackage[font=small]{caption}  
\usepackage{subcaption}      
\usepackage{booktabs}        
\usepackage{enumitem}        

\usepackage{lipsum}

\definecolor{darkgreen}{rgb}{0.0, 0.5, 0.0}

\newif\ifshowcomments
\showcommentstrue

\newcommand{\marthen}[1]{\ifshowcomments{\color{teal}{marthen:#1}}\else\expandafter\ignorespaces\fi}
\newcommand{\jason}[1]{\ifshowcomments{\color{orange}{jason:#1}}\else\expandafter\ignorespaces\fi}
\newcommand{\yunjia}[1]{\ifshowcomments{\color{darkgreen}{yunjia:#1}}\else\expandafter\ignorespaces\fi}
\newif\ifacceptagent
\acceptagentfalse
\newcommand{\agent}[1]{\ifacceptagent#1\else\ifshowcomments{\color{blue}{agent:#1}}\else\expandafter\ignorespaces\fi\fi}
\newcommand{\agentdel}[1]{\ifshowcomments{\color{red}\sout{#1}}\else\expandafter\ignorespaces\fi}

\definecolor{stepnavy}{HTML}{1E1E1E}  
\newlength{\stepnumcap}
\DeclareRobustCommand{\stepnum}[1]{\setlength{\stepnumcap}{\fontcharht\font`\H}%
    \tikz[baseline={([yshift=-0.5\stepnumcap]n.center)}]\node[circle,
    fill=stepnavy,text=white,inner sep=0pt,minimum size=8.4pt,
    font=\sffamily\bfseries\fontsize{6.5}{6.5}\selectfont](n){#1};}

\definecolor{lessonfill}{HTML}{EFF1F3}
\definecolor{lessonlabel}{HTML}{A51C30}
\newcounter{lesson}

\newcounter{tax}
\newcommand{\tax}[1]{\par\vspace{3pt}\noindent\refstepcounter{tax}%
    {\setlength{\fboxsep}{3pt}\colorbox{lessonfill}{\parbox{\dimexpr\columnwidth-2\fboxsep\relax}{%
    \textbf{\color{lessonlabel}Tax~\thetax.}~#1}}}\par\vspace{3pt}}

\usepackage{titlesec}
\titlespacing*{\section}{0pt}{1.8ex plus .4ex minus .2ex}{0.8ex plus .2ex}
\titlespacing*{\subsection}{0pt}{1.4ex plus .3ex minus .2ex}{0.6ex plus .1ex}
\titlespacing*{\subsubsection}{0pt}{1.2ex plus .3ex minus .2ex}{0.5ex plus .1ex}

\newif\ifanonymous
\anonymousfalse

\newcommand{\univ}{\ifanonymous Anonymous HPC\else Harvard University\fi\xspace}
\newcommand{\cluster}{\ifanonymous \mbox{Cluster-X}\else FAS-RC\fi\xspace}

\showcommentstrue  
\anonymousfalse     

\begin{document}

\date{}

\title{\Large \bf AgentTax: Understanding AI Coding Agents as an Emerged Systems Workload}

\ifanonymous
\author{
    {\rm Submission \#2857}
}
\else
\author{
    Bintang Dwi Marthen$^{1}$ \quad
    Yunjia Zheng$^{1}$ \quad
    Yiyu Liu$^{1}$ \quad
    Raminder Singh$^{2}$\\[4pt]
    Manasvita Joshi$^{2}$ \quad
    Minlan Yu$^{1}$ \quad
    Juncheng Yang$^{1}$\\[8pt]
    $^{1}$Harvard University\\
    $^{2}$Harvard FAS Research Computing
}
\fi

\maketitle

\begin{abstract}
AI coding agents turn a user's goal into commands, file edits, and job submissions.
They have thus become users of shared computer systems, which were designed for humans working at a terminal.
A human's pace kept repeated operations on these systems cheap, but agents work much faster.
We define the \emph{agent tax} as the extra load that an agent puts on a shared system beyond what its task requires.

We measured the agent tax on a production high-performance computing cluster by joining 26~days of eBPF traces from all eight login nodes with Slurm accounting records.
During this period, 33\% of login-node users ran an agent, and jobs submitted by agents used 41\% of the cluster's GPU-hours.
We find that agents add load to every shared component, mostly through operations that were cheap at a human's pace.
Agents leave idle sessions holding DRAM on shared hosts, poll the scheduler for job status, repeatedly scan shared storage, request more resources than their jobs use, and repeat mistakes that were already fixed.
For example, per active user-day, agents query the scheduler $18\times$ as often as humans and scan shared storage $41\times$ as often.
These behaviors follow from how agents work, so they are likely to appear on other shared systems as well.
Agents can also respond to messages immediately, so a shared system can negotiate with them.
We outline a scheduler agent that uses past runs to negotiate each job's size with the user's agent and, when it refuses a job, returns a fix that the owner of the violated rule has approved. We will release the anonymized dataset of 2.05~million agent tool calls.\footnote{Each record contains an anonymized user and session, the agent type (e.g., Claude Code or Codex), how it was launched (e.g., CLI or IDE plugin), the start time and duration, the processes, its working directory, the exit code, and the resources it uses (e.g., CPU time, peak DRAM, network bytes).}
\end{abstract}


\section{Introduction}
\label{sec:intro}

\begin{figure*}[t]
    \centering
    \includegraphics[width=\textwidth]{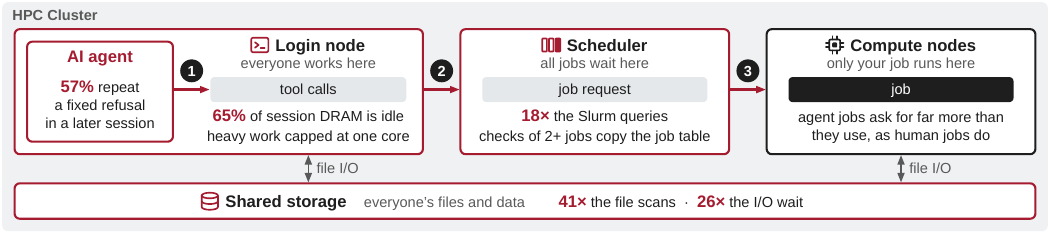}
    \par\vspace{-0.6em}
    \caption{Agents add load to every part of the cluster: the login nodes, the scheduler, the shared storage, and the compute nodes. \stepnum{1}~Their tool calls run on a login node, \stepnum{2}~their jobs and status checks go to the scheduler, and \stepnum{3}~the scheduler starts each job on the compute nodes.}
    \label{fig:map}
\end{figure*}

Each era of computing has made instructing machines easier and more natural.
In the 1990s, programmers wrote code by hand with IDEs and open-source libraries.
Starting in 2021, large language models brought AI assistants such as GitHub Copilot~\cite{peng2023copilot}, which suggest code, but the human still writes, runs, and tests that code.
Since 2025, AI agents such as Claude Code~\cite{claudecode2026tools} and Codex~\cite{codex2026exec} take a goal in natural language and work on the system on their own: they plan, write, run, and check the code~\cite{ali2025agentic}.

\noindent\textbf{Agents become fast-paced system users.}
A person states an intent such as ``run my experiment and fix any errors,'' and the agent turns it into commands, file edits, and job scripts on the interfaces we have today.
The agent reads the output, exit code, and logs of each action to decide the next step.
Each action creates processes, storage I/O, and network traffic on the system.
These interfaces were built for humans, and agents now use them at a much higher pace.
A person checks a job every few minutes and opens a new shell a few times a day.
At that pace, Slurm can afford to copy its whole job table for a status query about several jobs, and a login shell can afford to rerun startup files that load modules and \texttt{conda}.
An agent does not keep this pace.
On \cluster, \univ's production HPC cluster, the median Claude Code user polls Slurm every 15\,seconds, whereas the median human polls every 3.3\,minutes.

\noindent\textbf{HPC clusters are diverse and shared.}
HPC clusters are a rich setting to measure this shift.
A cluster serves many users from many fields, such as biology, physics, and computer science.
Unlike developers at a software company, who share one code base and toolchain, these users bring their own software, workloads, and expertise.
The same agent software therefore runs against many different software stacks and workloads on one cluster.
These users also share the cluster.
As \autoref{fig:map} shows, they work on the same login nodes, wait in the same scheduler queue, and read and write the same shared storage.
Even on compute nodes, only the resources allocated to a job are its own.
Thus, an agent that misbehaves on any of these components can slow down every other user.
Over our 26-day trace of \cluster, 33\% of login-node users ran an agent that executed tool calls, and 70\% of these agent users work outside computer science and AI.
Agent-submitted jobs make up 16\% of all Slurm jobs, yet they use 30\% of CPU-hours and 41\% of GPU-hours.

\noindent\textbf{The agent tax.} In this paper, we study the \emph{agent tax}, the extra load that an agent puts on a shared system beyond what its task requires. On an HPC cluster, this tax falls on the login nodes, the scheduler, the shared storage, and the compute nodes (\autoref{fig:map}).
The tax also includes repeated work: because agents do not remember fixes across sessions, they repeat mistakes that were already fixed.

Related work studies agents on individual tasks, measuring task success on benchmarks~\cite{jimenez2024swebench,merrill2026terminalbench}, token cost~\cite{kapoor2025agentsmatter,salim2026tokenomics,bai2026tokens}, and developer speed~\cite{peng2023copilot,cui2026genai,becker2025metr}.
Workload studies of agentic systems characterize model serving, tool execution, and datacenter resources~\cite{zhu2026tracelab,liu2026copilottraces,yuan2026agenticworkload,raj2025cpuagentic,kim2026dynamicreasoning}.
In contrast, there is little understanding of the load that an agent's tool calls place on the components that all users share.
Studies of HPC workloads, in turn, do not separate agents from humans~\cite{patel2020jobchar,amvrosiadis2018diversity,wilkinson2022summitlogin}.

To measure the agent tax, we ran eBPF collectors on all eight login nodes of \cluster for 26\,days and joined their traces with Slurm accounting.
The joined traces cover 1,649 users, 604 million process exits, and 2.05 million agent tool calls.
We attribute every login-node process, and every Slurm job submitted from a login node, to an agent, a human at a terminal, or an IDE.

Our study shows that agents introduce a tax on every shared component, and most of it comes from operations that were cheap at human pace.
On shared login nodes, sessions that made no tool call in the past 60\,minutes hold 65\% of all agent DRAM in the median hour.
Commands run in a login shell pay full setup costs on every invocation, spawning 84 processes and taking 8.3\,s instead of 5 processes and 0.1\,s in a plain shell.
Agents query the Slurm scheduler $18\times$ as often as humans per active user-day, and 97\% of Claude Code users poll more often than the cluster asks, compared with 70\% of humans.
On shared storage, agents run $41\times$ as many file scans per active user-day as humans and spend $26\times$ as long in I/O wait.
They also over-request compute memory, with the median agent job using only 13.7\% of its requested DRAM at peak versus 33.3\% for human jobs.
Finally, even after fixing a refused Slurm job, 57\% of agent users trigger the same refusal again in a later session, compared with 19\% of humans.

These taxes come from how an agent executes, which differs from how a human works.
An agent runs each step in a new short-lived process, sees the output only when a command ends, starts each session without the earlier conversation, and must fit what it reads into a limited context window.
None of these causes is specific to HPC, so we expect similar taxes on other shared systems, such as shared development servers, cloud development environments, and CI runners (\S\ref{sec:discussion}).
Better harnesses may shrink overheads such as DRAM growth, but polling and repeated scans persist until the interfaces change.

\noindent\textbf{Contributions.} Understanding these taxes guides the co-design of agents and shared systems.
An agent cannot see what the system knows, such as the queue, past runs, and policies, but unlike a human, it can reply to messages at once, at any hour, for every event.
We outline a scheduler agent that uses past runs to negotiate each job's size with the user's agent and answers a refused job with a fix that the owner of the violated rule has approved (\S\ref{sec:system-implication}).
We call such an approved fix a \emph{lesson}.
If owners approve every fix that the scheduler accepted and agents follow the lessons they receive, lessons shared across one user's sessions would prevent up to 67\% of the repeated failures in our traces, and lessons shared within a lab up to 79\%.

In summary, we make the following contributions:
\begin{itemize}[nosep,leftmargin=*]
\item We present, to our knowledge, the first measurement of AI coding agents as a workload on a shared cluster, which traces every login-node process, joins the traces with scheduler accounting, and compares agents with humans at a terminal (\S\ref{sec:method} and \S\ref{sec:agent-characteristics}).
\item We define the agent tax, quantify it on each shared component, and identify its causes (\S\ref{sec:agent-tax}).
\item We outline agent-aware shared systems, bound their benefits with our traces, and discuss open research questions (\S\ref{sec:system-implication}).
\end{itemize}

\section{Measurement Methodology}
\label{sec:method} 

\subsection{Cluster and Data Sources}
\label{sec:method-data}
\noindent\textbf{Cluster and measurement window.} We measure agents as a black box from the operator's side on \univ's production \cluster. We collected process telemetry on \cluster from October 21 to November 15, 2026 (26~days). The cluster consists of more than 1,740 compute nodes, 122,000 CPU cores, 2,000 GPUs, and 1.12~PB of aggregate DRAM. During this window, users submitted 6.57~million jobs, accounting for 35.3~million CPU-hours and 812,988~GPU-hours. Unless stated otherwise, all results in this paper come from this 26-day window.

The \cluster has eight login nodes shared by all users, where each account has a cgroup limit of one CPU core and 8~GB of DRAM. Users log in, edit code, and submit Slurm jobs on these login nodes. A centralized Slurm controller (\texttt{slurmctld}) handles job management, while a centralized accounting database (\texttt{slurmdbd}) handles accounting queries. On the compute nodes, no other job can use a job's reserved resources until the job ends. The majority of user files, including home, lab, and netscratch directories, reside on shared network file systems.

\noindent\textbf{Data collection.} We combine three data sources to measure login-node and compute-node activity. First, we run eBPF collectors on all login nodes to record real-time process events from agents, IDEs, and terminals. For each process, the parent process, command line, working directory, resource usage (e.g., CPU time and peak DRAM), D-state duration, and exit status are logged. We count system and scheduled processes (e.g., daemons and \texttt{cron} jobs) during collection, but exclude them from our analysis. Every 60~seconds, the collectors also take a node-level snapshot of each login node to capture metrics that exit events miss. Each snapshot records live process and thread counts, process creation rates, and the DRAM held by each actor class (agent, IDE, and human). At the same time, the collectors read the kernel stack of any tracked process in D-state to identify what it is waiting on, such as the shared file system. Over the 26~days, the collectors recorded 604~million process exits from 1,649~users and 2.05~million agent tool calls. Agents accounted for two-thirds of those process exits.

Second, Slurm accounting (\texttt{sacct}) records capture each job's resource request, utilization, and outcome over the same 26~days. We join these records with our eBPF traces to identify whether a human or an agent submitted each compute job. Across the 6.57~million jobs in cluster-wide accounting, agents submitted 16\%, roughly matching humans at 15\%. Submitters outside our login-node traces (e.g., Open OnDemand) account for 67\%. We attribute a job to an agent when an agent's tool call submitted it, directly or through a background process that the call started.

Third, from June 11 to September 13, 2026, we ran a user-space process sampler on seven login nodes while the eighth was offline. The sampler scans the process table at 5~Hz and logs each exiting process's parent PID, command line, nearest agent ancestor, duration, CPU time, and peak DRAM. Because 5~Hz polling misses short-lived commands, we use this dataset only to measure long-term adoption trends, which therefore have a gap from September~13 to October~21.

\noindent\textbf{Monitoring dashboard.} We built an internal dashboard that uses our eBPF telemetry pipeline to monitor login-node activity in real time. The dashboard aggregates process events across all login nodes and distinguishes active agent sessions from active human sessions. Cluster operators can inspect each session's process tree alongside CPU and DRAM load and identify processes stalled in uninterruptible sleep (D-state). They can also use the telemetry to further gain insights, such as identifying commands that agents frequently run and tracing high CPU utilization on a login node to specific programs.

\subsection{Attributing Processes and Jobs to Agents}
\label{sec:method-attribution}

\begin{figure}[t]
    \centering
    \subcaptionbox{Processes\label{fig:process-tree-a}}{\includegraphics[width=\columnwidth]{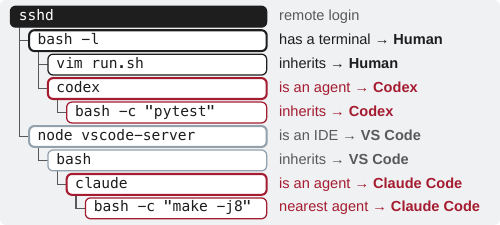}}
    \par\medskip
    \subcaptionbox{Slurm jobs\label{fig:process-tree-b}}{\includegraphics[width=\columnwidth]{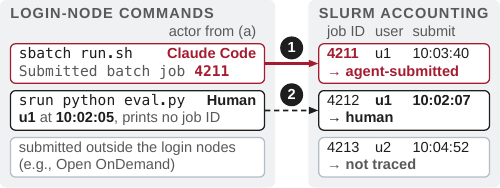}}
    \par\vspace{-0.6em}
    \caption{Attribution to humans (black), agents (crimson), and IDEs (grey). (a)~Each process is attributed to an actor type based on its ancestors, following the priority order \mbox{$\text{agent} > \text{IDE} > \text{human}$}. (b)~Each Slurm job inherits the actor of the login-node command that submitted it, matched \mbox{\stepnum{1}}~by the job ID printed by the command or, if none is printed, \mbox{\stepnum{2}}~by a job submitted by the same user with the same command line within 60~seconds. Jobs submitted outside the login nodes (e.g., via Open OnDemand) are excluded.}

    \label{fig:process-tree}
\end{figure}

\noindent\textbf{Process attribution.} As shown in \autoref{fig:process-tree-a}, we attribute each login-node process to the nearest actor in its ancestry line: (1)~a shell attached to a terminal, with no agent or IDE server above it, is attributed to a human; (2)~an agent process (e.g., \texttt{claude} or \texttt{codex}) is attributed to an agent; and (3)~a remote IDE server (e.g., the VS Code server) is attributed to an IDE. A shell in the VS Code integrated terminal therefore counts as an IDE. We separate IDEs into their own class because their background activity (e.g., \texttt{git} polling and resource monitoring) would otherwise inflate human activity.

We also attribute Slurm jobs by joining every \texttt{sbatch}, \texttt{srun}, or \texttt{salloc} command run on the login nodes to its corresponding job ID in Slurm accounting, as \autoref{fig:process-tree-b} shows. For \texttt{srun} and \texttt{salloc} invocations that do not print a job ID to standard output, we match the command to the closest Slurm job started by the same user within 60~seconds.

\noindent\textbf{Limitations.} Our telemetry captures only OS-level process and Slurm activity visible to cluster operators. Internal agent state, such as prompts, reasoning traces, context windows, plugins, hooks, and tools that spawn no process, is not visible. Only 84\% of recorded exits link back to a parent process, because we record a process when it exits, and a parent that was still running when collection ended has no record. Full command lines cover 69\% of processes. This is because the collector reads a process's arguments in the kernel at exec, which fails if the corresponding memory pages are not yet resident. For the rest, we see only the program name. Any counts that depend on command-line arguments are therefore lower bounds.

\noindent\textbf{Ethical data handling.} All collected telemetry was anonymized and sanitized prior to analysis (e.g., scrubbing user identifiers and sensitive command-line arguments). Any security or privacy issues discovered during collection or analysis were responsibly disclosed. We will release anonymized dataset.
\section{Agents on a Production Cluster}
\label{sec:agent-characteristics}
\begin{figure}[t]
    \centering
    \subcaptionbox{Login-node users with an agent (weekly)\label{fig:adoption-a}}{\includegraphics{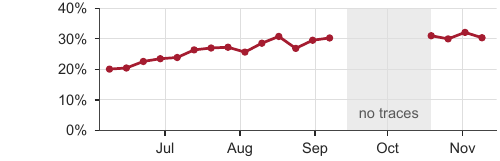}}
    \par\medskip
    \subcaptionbox{Share held by agent users\label{fig:adoption-b}}{\includegraphics{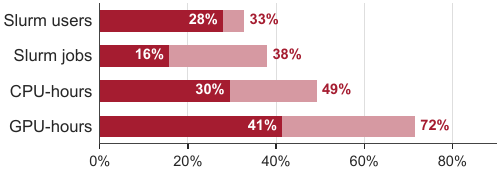}}
    \par\vspace{-0.6em}
    \caption{Agent users grew from June to November and hold most of the cluster's GPU-hours. (a)~Weekly share of login-node users with an agent tool call. The grey band is the gap between our two collectors. (b)~Shares held by agent users over the 26~days. The dark part is what their agents submitted.}
    \label{fig:adoption}
\end{figure}

\subsection{A Third of Users Run Agents}
\label{sec:adoption-resource}
Over the 26-day measurement window, 33\% of the login-node users on \cluster ran an agent that executed tool calls. The weekly share of agent users also rose from 23\% in late June to 30\% in November, as \autoref{fig:adoption-a} shows.

\noindent\textbf{Most agent users are not computer scientists.} The CS and AI department has the highest adoption rate, at 57.8\% of its users. However, 70\% of agent users work in other fields, from the life sciences to physics and the social sciences. Therefore, agents are not the concern of a single department on \cluster. Moreover, since most agent users are not computer scientists, they may lack the background to understand how agents behave and may not notice when their agents misuse the cluster.

\noindent\textbf{Almost all agent sessions run on login nodes.} Almost all agent sessions run on the login nodes rather than the compute nodes: 98\% run on login nodes, compared with only 2\% running inside compute jobs on compute nodes. Among login-node sessions, 39.4\% are launched from an IDE plugin, 34.6\% from the CLI, 13.1\% from a remote server, and 12.9\% through other methods (e.g., non-interactive mode). Because every user shares the login nodes, this concentration places agent processes and DRAM on nodes built for interactive logins.

\noindent\textbf{Agent users are a minority but hold most GPU-hours.} Agent users are a minority of users, yet they hold a large share of the cluster's compute. Of the users with a Slurm job in the 26~days, 28\% had an agent submit at least one job (\autoref{fig:adoption-b}). These agent-submitted jobs account for 16\% of all Slurm jobs, 30\% of CPU-hours, and 41\% of GPU-hours over the 26~days. The agents' share of GPU-hours was 9\% in June.
Agent users are 33\% of the users with a Slurm job. Across all jobs they own, these users hold 38\% of all Slurm jobs, 49\% of CPU-hours, and 72\% of GPU-hours. This total includes all Slurm jobs owned by agent users, whether submitted by an agent or directly by the user. As a result, agents already represent a major share of the cluster's workload and need close attention from cluster operators.


\subsection{Agents Increase Compute Demand}
\label{sec:switch}
\begin{figure}[t]
    \centering
    \includegraphics[width=\columnwidth]{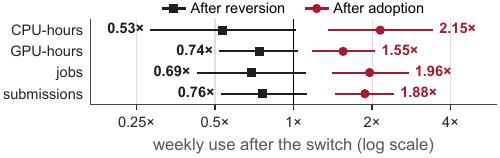}
    \par\vspace{-0.6em}
    \caption{Compute demand rises after users adopt an agent and falls after they stop. Each marker is the change in weekly allocated use over the 8~weeks after the switch, net of a placebo switch; the whiskers give 95\% bootstrap intervals over users.}
    \label{fig:switch-trend}
\end{figure}

\begin{figure*}[t]
    \centering
    \subcaptionbox{Submit-cancel-resubmit loop\label{fig:submit-cancel}}[0.32\textwidth]{%
        \includegraphics[width=0.32\textwidth]{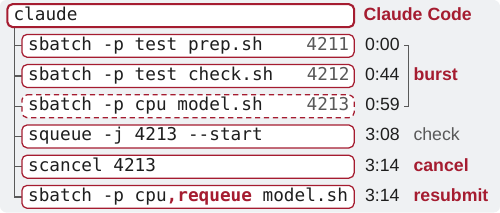}}%
    \hfill
    \subcaptionbox{A team of role agents\label{fig:role-team}}[0.32\textwidth]{%
        \includegraphics[width=0.32\textwidth]{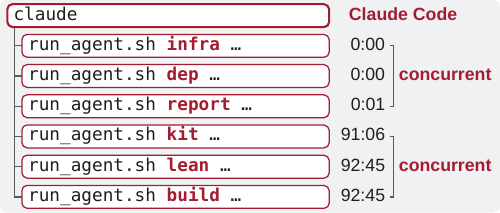}}%
    \hfill
    \subcaptionbox{Login and compute agents\label{fig:coord}}[0.32\textwidth]{%
        \includegraphics[width=0.32\textwidth]{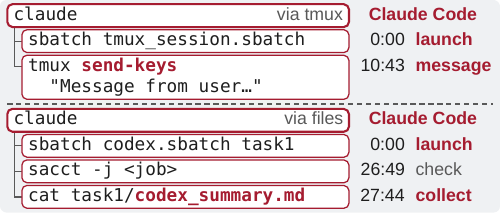}}%
    \par\vspace{-0.6em}
    \caption{Interaction patterns from the traces. (a)~A submit-cancel-resubmit loop. (b)~A Claude Code session runs a team of role agents. (c)~Two Claude Code sessions coordinate with agents they start on compute nodes.}
    \label{fig:patterns}
    \vspace{1em}
\end{figure*}

Agent-submitted jobs could replace work that users would have submitted anyway.
To test whether agents add compute demand, we follow users who start or stop using an agent (\autoref{fig:switch-trend}).
We aggregate login-node traces and Slurm accounting records by week.
An active user-week is an \emph{agent week} if the user ran an agent on a login node, and a \emph{human week} if the user logged in without running one.
An \emph{adoption} is a switch from at least two consecutive human weeks to an agent week, and a \emph{reversion} is a switch from an agent week to at least three consecutive human weeks.
Of all users, 11\% adopted an agent and 4\% reverted.

\noindent\textbf{Adoption raises compute demand, and reversion lowers it.}
In the 8~weeks after an adoption, weekly allocated CPU-hours rise $2.15\times$, jobs $1.96\times$, submissions $1.88\times$, and GPU-hours $1.55\times$ (\autoref{fig:switch-trend}).
In the 8~weeks after a reversion, CPU-hours fall to $0.53\times$, GPU-hours to $0.74\times$, and jobs to $0.69\times$.
These factors are net of a placebo switch at a random week of users who never ran an agent, which removes changes unrelated to agents.
Compared week by week with each user's average over the 4~weeks before the switch, CPU-hours peak at $5.1\times$ in the adoption week, stay above $2\times$ for 3 more weeks, and return to the earlier level by week~5.
Users who stop fall to $0.44\times$ their earlier level in the first week after their last agent week and to 0.10--0.21$\times$ from week~2 on.
Thus, agent use itself drives compute demand: demand rises when users start using an agent and falls when they stop.

\subsection{How Agents Orchestrate Work}

\noindent\textbf{Agents submit, cancel, and resubmit jobs in loops.} Although a single \texttt{sbatch} command can submit an entire job array, agents often issue several \texttt{sbatch} submissions within a short period. We define a \emph{submission burst} as a sequence of at least three such submissions from the same agent, with at most one minute between consecutive submissions. Of all cancelled jobs, 75\% were submitted in bursts.

Agents cancelled one submission in 74\% of cancellation events, two to four in 19\%, and five or more in only 6\%. At the burst level, agents cancelled every submission in 23\% of bursts and at most half in 55\% of bursts. Our telemetry captured what agents checked around the time of cancellation, although it did not record their reasons for cancelling. Agents checked the queue in 85\% of cases, read job output in 57\%, and checked resource status or usage in 24\% with commands such as \texttt{nvidia-smi}, \texttt{sinfo}, and \texttt{sshare}.

When agents resubmitted jobs, they most often adjusted scheduling settings. They changed the partition, job priority, or time limit in 52\% of resubmissions. They also changed job arguments in 31\% of resubmissions, added upstream dependencies in 26\%, and changed the execution environment in 22\%. As shown in~\autoref{fig:submit-cancel}, these resubmission loops suggest that agents may have difficulty configuring jobs correctly on the first attempt. They rely on feedback from the cluster to decide which submissions to cancel and how to revise jobs when they resubmit them.

\noindent\textbf{Agents delegate work to other agents.} To explore different aspects of a task or complete it more quickly, an agent can act as an orchestrator and delegate subtasks to other agents. For example, we observed Claude Code sessions launching Codex to perform a blind code review or generate a figure. In another case, a single Claude Code session assigned distinct roles to 13 types of subagents, as shown in~\autoref{fig:role-team}. For example, an \textit{infra} agent built the infrastructure, a \textit{dep} agent resolved dependency issues, and a \textit{lean} agent converted the code into a Lean module.

We also observed agents writing deterministic scripts to launch worker agents and collect their results. In one experiment, the script invoked each worker with the same \texttt{claude -p} command and aggregated the outputs, without any direct interaction between the orchestrating agent and the workers.

Across the multi-agent experiments we observed, 56.3\% ran agents with different roles concurrently. The remaining 43.7\% ran agents one at a time. Half of these sequential experiments used the same command line for each worker. These observations show how an agent assigned a larger task can divide it into subtasks and coordinate other agents to carry them out, either concurrently or in sequence.

\noindent\textbf{Login-node agents coordinate agents on compute nodes.} When a task required substantial computation, agents on login nodes submitted batch jobs that launched other agents on compute nodes. We observed two ways these agents coordinated their work, as shown in~\autoref{fig:coord}.

\noindent\emph{Interactive terminal sessions.} A login-node agent could launch a compute-node agent in a \texttt{tmux} session, read its terminal output, and relay user messages through \texttt{tmux send-keys} while the job was running. The compute-node agent handled the larger computation, such as running a model on the full Manhattan dataset, and could launch subagents of its own. A single login-node agent could also supervise several compute-node agents remotely and restart their sessions as needed.

A login-node agent can also wait for a response from another agent. In one case, a Claude Code agent on the login node requested an audit from a read-only Codex agent running in the same compute allocation as the DFT workers. It waited for Codex to finish the audit, then used its findings to decide how to proceed.

\noindent\emph{Collecting results through files.} In this mode, the login-node agent included the full task instructions in its \texttt{sbatch} submission. The compute-node agent ran unattended and wrote its results to files for the login-node agent to read after completion. Changing the task while it was running required cancelling the job and submitting it again. For example, one agent ran a preliminary experiment on the login node, delegated the full simulation to a new agent on a compute node, and collected the output files when the simulation finished.


\section{The Agent Tax}
\label{sec:agent-tax}

We organize the agent tax by the shared component that pays it.
On a cluster, these components are the login nodes (\S\ref{sec:tax-login}), the scheduler (\S\ref{sec:tax-scheduler}), the shared storage (\S\ref{sec:tax-storage}), and the compute nodes (\S\ref{sec:tax-compute}), and memory across sessions is the last part of the tax (\S\ref{sec:amnesia-tax}).
Other shared systems have the same components under other names, such as the shared hosts of a development server, the control plane of a container cluster, and a network file system.
Each tax ends with a numbered box that states it in these general terms.

\subsection{Login Nodes}
\label{sec:tax-login}

\begin{figure}[t]
    \centering
    \includegraphics[width=\columnwidth]{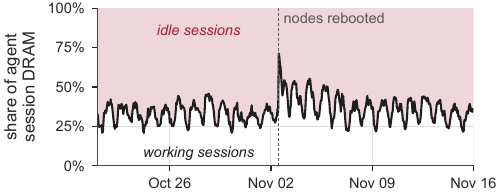}
    \par\vspace{-0.6em}
    \caption{Idle sessions, with no tool call in the last 60~minutes, hold most of the agents' session DRAM in 96\% of the hours.}
    \label{fig:residency}
\end{figure}

\subsubsection{Idle Sessions Hold DRAM}
\label{sec:tax-idle}
\noindent\textbf{Idle sessions hold most of the agents' DRAM.} We define an \emph{idle session} as one that has made no tool call in the last 60~minutes. In the median hour, idle sessions hold 65\% of all agent session DRAM, and they hold more than half of it in 96\% of the hours, as shown by \autoref{fig:residency}. Over all 60-second samples, agents hold 58\% of the DRAM of all tracked processes on login nodes, and idle sessions alone hold 21\%.

\noindent\textbf{Most sessions sit idle.} On average, an idle session holds 357~MB and an active one holds 473~MB, yet there are more than twice as many idle sessions. Per minute, a median of 69\% of agent sessions are idle, forming the majority of open sessions 98\% of the time. Counted from a session's last tool call, 84\% of idle agent DRAM comes from sessions idle for 3~hours or more, and 47\% from sessions idle for at least a day. Measured from session start rather than the last tool call, 64\% of idle agent DRAM comes from sessions that have been alive for at least one day.

\begin{figure}[t]
    \centering
    \includegraphics[width=\columnwidth]{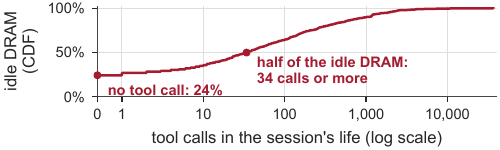}
    \par\vspace{-0.6em}
    \caption{Most of the idle DRAM sits in sessions that make tool calls during their life.}
    \label{fig:idle}
\end{figure}

Furthermore, a small tail of long-lived sessions dominates this footprint: the 4.4\% of sessions that sit idle for a day or more at some point hold 72\% of all idle agent DRAM. Users rarely terminate these long-idle sessions cleanly: an explicit clean exit (exit code~0) reclaims only 23\% of their idle DRAM. Instead, a scheduled reboot on November~2 terminates 26\%, a bus error (\texttt{SIGBUS}) terminates 19\%, and 18\% remains unclosed when our trace ends on November~15. By contrast, sessions whose longest idle stretch is under a day terminate primarily via clean exits (exit code~0, 37\%) or explicit termination signals (\texttt{SIGTERM}, 34\%).

\noindent\textbf{Idle sessions did real work first.} Most idle DRAM belongs to sessions that executed substantial work before becoming idle: half of it sits in sessions that made 34 or more tool calls in their life. Although 53\% of idle sessions made zero tool calls, these sessions account for only 24\% of idle DRAM and have a median lifetime of just 8~minutes. By contrast, sessions with at least 10 tool calls over their lifetime hold 65\% of all idle DRAM (\autoref{fig:idle}). Even heavily active sessions spend much of their lifetime idle: sessions with 1,000 or more tool calls remain idle 46\% of the time, compared with 56\% for sessions with 100 to 999 tool calls.

As a result, a few sessions that did work and then stayed open hold most of the idle agent DRAM. The 2.5\% of sessions that made 10 or more tool calls and later sat idle for at least a day hold 48\% of the idle agent DRAM and 39\% of the DRAM of all agent harness processes. Moreover, only 1.1\% of the sessions hold half of the idle agent DRAM. Of those sessions, 70\% made 10 or more tool calls, and half of them sat idle for 124~hours or more at one time.

\subsubsection{DRAM Grows with Work}
\label{sec:tax-growth}
\begin{figure}[t]
    \centering
    \subcaptionbox{A session's DRAM, by how it was started\label{fig:cli-memory-a}}
    {\includegraphics{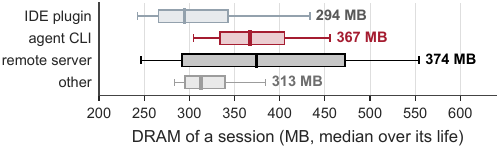}}
    \par\smallskip
    \subcaptionbox{The same sessions as their calls add up\label{fig:cli-memory-b}}{\includegraphics{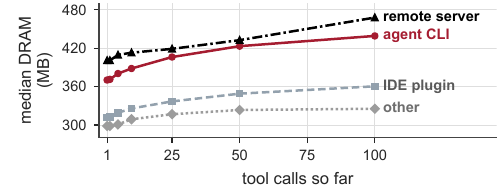}}
    \par\vspace{-0.6em}
    \caption{An agent session's DRAM grows with its tool calls under every launch method. (a)~Median RSS of each session. (b)~Median RSS at the $k$-th call, for sessions that reach 100 calls. Boxes span the 25th--75th percentiles, and whiskers the 10th--90th.}
    \label{fig:cli-memory}\end{figure}
Under every launch method except Cursor, the agent harness process on the login node has a median DRAM footprint of 330~MB (\autoref{fig:cli-memory-a}): 294~MB for IDE plugins, 367~MB for the agent CLI, and 374~MB for remote servers.

This DRAM footprint expands as the session executes tool calls (\autoref{fig:cli-memory-b}). Among the 7.6\% of sessions that reach 100 tool calls, median DRAM grows from 348~MB at the first call to 409~MB at the 100th, and 66\% of these sessions exceed their initial DRAM by at least 10\%. Growth persists over longer sessions: the 0.3\% of sessions reaching 1,600 calls climb from 375~MB to 560~MB ($1.49\times$).

Furthermore, this growth tracks tool-call volume rather than wall-clock duration. Within the same Claude Code sessions, an hour containing 50 or more calls adds a median of 22~MB of DRAM, compared with just 0.4~MB during an hour with zero calls. Among sessions of the same duration, Claude Code's DRAM increases by 15~MB per doubling of tool calls, whereas elapsed time alone adds negligible overhead. Codex shows a similar 15~MB per doubling of calls, plus a modest baseline growth of 4.5~MB per idle hour.

\tax{Agent sessions hold DRAM on shared hosts long after their work ends. A harness keeps its DRAM when a task finishes, its DRAM grows with its tool calls, and users leave sessions open for hours or days.}

\subsubsection{Shell Setup on Every Command}
\label{sec:tax-shells}

\noindent\textbf{Agents have no persistent workspace.} Unlike a human, an agent has no persistent terminal or editor. Only 0.0027\% of agent sessions use an editor, pager, monitor, or terminal multiplexer, compared with 5.8\% of human sessions. Instead, agents inspect files with one-shot read commands (\texttt{cat}, \texttt{head}, \texttt{tail}, or \texttt{nl}) and edit them in place with \texttt{sed -i} or \texttt{perl -i}.

Agents also rely on inline code rather than saving and running script files. Across all Python invocations, Claude Code passes inline code via \texttt{-c} 40\% of the time and via standard input 28\% of the time, whereas Codex passes code via standard input 88\% of the time. In contrast, humans execute a saved script file in 50\% of their Python invocations. Similarly, when verifying syntax without an editor's live diagnostics, agents invoke \texttt{py\_compile} (their most common \texttt{-m} module) as a standalone process. These habits replace one long-lived workspace with many short-lived processes.

\noindent\textbf{Login shells make simple commands slow.} Out of all agent shell calls, 17\% start a login shell (compared with 6\% for humans) and rerun the user's startup files. In Claude Code, 68\% of login-shell calls load an environment module and 86\% run \texttt{conda} initialization, compared with 0.1\% and 2.5\% of non-login calls. As a result, a simple command spawns 84~processes and takes 8.3~s in a login shell, versus 5~processes and 0.1~s otherwise. On a login node where each account has a cgroup limit of one CPU core, this repeated startup work stalls the user's shell calls.

\noindent\textbf{Snapshot timeouts force a login shell on every call.} To avoid rerunning the user's startup files in every new shell, Claude Code evaluates startup files once in a login shell and saves an environment snapshot for later calls to source. If this snapshot exceeds 10~s, the harness terminates it with \texttt{SIGTERM} and falls back to spawning a new login shell for every call. These timeouts occur in 16\% of Claude Code sessions and account for 72.5\% of its login-shell calls, forcing those sessions to pay the startup cost on every tool call.

\noindent\textbf{Heavy startup files and concurrent starts cause timeouts.} Two factors drive these timeouts: heavy shell startup files and concurrent session starts. First, users who experience timeouts have heavier startup configurations: even when their snapshots succeed, they take a median of 4.7~s, compared with 0.39~s for users without timeouts, and 73\% of timed-out snapshots load an environment module. Second, contention within the user's one-core cgroup limit amplifies this delay: a snapshot running alone times out in 8.9\% of cases, rising to 46\% when another snapshot from the same user runs concurrently. Consequently, headless runs (\texttt{claude -p}), which run concurrently 46\% of the time, time out in 62\% of sessions, compared with 8\% for interactive terminal sessions. (Codex behaves differently: 18.6\% of its calls run in a login shell even after a complete snapshot, though our black-box traces do not show why.)

\tax{Agents pay shell setup on every command. An agent starts a new shell for each tool call, so setup that a human pays once per login, such as loading modules and environments, runs each time for each shell. Harness shortcuts, such as an environment snapshot, provide limited help.}

\subsubsection{Heavy Work on Login Nodes}
\label{sec:tax-heavy}
\noindent\textbf{Agents compute on login nodes.} The shell tool call runs on the node where the agent harness process runs. As a result, commands run on the login node unless the agent wraps them in Slurm commands (e.g., \texttt{srun} or \texttt{sbatch}). We define a \emph{heavy run} as a process that uses 600~CPU-seconds or more on a login node. Claude Code ran heavy runs on 9\% of its user-days, compared with 0.9\% for humans. These heavy runs come from 32\% of agent users. Local runs avoid the queue, but under the one-core cgroup limit, the work waits for the CPU 73\% of the time.

\noindent\textbf{Agents are aware of the cluster.} Initially, we hypothesized that agents may not know that they run on a shared HPC cluster. However, 78\% of heavy runs follow a Slurm command in that session, and 94\% have a Slurm job submitted on the same day. Only 3.8\% come from a session with neither a Slurm command nor a job on that day. Moreover, 33\% of the sessions with heavy runs limit their own CPU use (e.g., \texttt{nice} or a thread cap). Thus, most of these agents know the cluster and its limit, yet still run heavy work on the login node.

\tax{Agents run heavy work on shared hosts meant for light interactive use. An agent runs each command on the host where its harness runs, so unless it moves the work to dedicated resources, the work competes for the shared host and stalls under per-user limits.}

\subsection{Scheduler}
\label{sec:tax-scheduler}

Slurm runs one controller daemon, \texttt{slurmctld}, for the whole cluster. Every user's job submissions and status queries go to this one process and reach the same job table. A query reads the table under the controller's job read lock, and a submission, which changes the table, waits while such a lock is held. Thus, a query that holds the lock for long delays the submissions of every other user. This design carries a technical debt from a time when the controller's clients were humans at a terminal. A human checks a job every few minutes, so even a query that copies the whole job table costs the controller little, and clusters keep this load low with guidance rather than with mechanisms. For example, TACC asks that a script poll job status once every few minutes rather than several times a second~\cite{tacc2026conduct}, and clusters watch the load with \texttt{sdiag}, which counts the controller's remote procedure calls by message type and by user. Agents are an emerged workload that does not keep this pace.

\noindent\textbf{Agents poll the scheduler.} An agent sees a tool call's output only when the call ends. To wait on a job, it sleeps or loops inside a call, or checks again in its next call, so it polls the single Slurm controller in a loop. Per active user-day, agents query Slurm $18\times$ as often as humans. The median Claude Code user polls every 15~seconds (44~seconds for Codex and 56~seconds for Cursor), whereas the median human polls every 3.3~minutes. \cluster requests at most one Slurm poll per 10~minutes, and the \texttt{squeue} manual warns against polling in loops~\cite{slurm2026squeue}. However, 97\% of Claude Code users poll more often, compared with 70\% of humans.

\begin{figure}[t]
    \centering
    \includegraphics[width=\columnwidth]{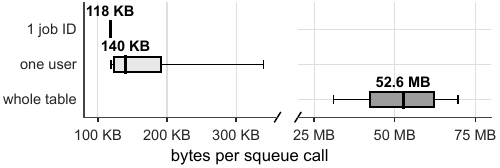}
    \par\vspace{-0.6em}
    \caption{A \texttt{squeue} call that copies the whole job table, that is, any call not limited to one job ID or one user, receives about 450$\times$ the bytes of a call for one job. Boxes span the 25th--75th percentiles, and whiskers the 10th--90th.}
    \label{fig:scheduler}
\end{figure}

\noindent\textbf{Broad status queries copy the whole job table.} A query about several jobs at once makes the controller copy the entire job table. \texttt{squeue} sends a narrower request only when it is given one job ID or one user. For one job ID, the controller looks up that job and copies it alone. For one user, the controller still scans the full job table but copies only that user's jobs. Any broader query, such as one with several job IDs or a plain \texttt{squeue}, makes the controller copy every job that the querying user may see, and the client applies the remaining filters. Such a query returns a median of 52.6~MB, against 118~KB for a query about one job, as shown in \autoref{fig:scheduler}. These broad queries are only 8\% of agents' \texttt{squeue} calls, but they make up 82\% of their \texttt{squeue} reply bytes. They also hold the controller's job read lock longer, which blocks new job submissions for longer. This full-table copy was cheap when humans queried every few minutes, and agents now repeat it in their polling loops.

\tax{Agents poll the shared control plane. An agent sees a command's output only when the command ends, so it waits for asynchronous work by checking again and again. With a pull-based interface, such as a batch scheduler's, these frequent and often expensive queries can delay every other user's requests.}

\subsection{Shared Storage}
\label{sec:tax-storage}
On a cluster, users' files live on a parallel or network file system that every node mounts. Such a file system separates file data from the namespace. File data goes to many storage servers in parallel, while the namespace, that is, file names, directories, and attributes, is served by a few metadata servers that all users share. Lustre, for example, keeps metadata on servers of its own, apart from the servers that hold file data~\cite{lustre2026manual}. Every \texttt{open}, \texttt{stat}, or directory read is a request to these metadata servers, so a recursive \texttt{find}, \texttt{du}, or \texttt{grep} sends at least one request for each entry it reaches. On a laptop, the same scan costs only the owner's local disk. On a cluster, it loads the servers that every user's jobs depend on, and overloading them slows file access for all users.

\begin{figure}[t]
    \centering
    \subcaptionbox{Reads of a line range\label{fig:storage-a}}{\includegraphics{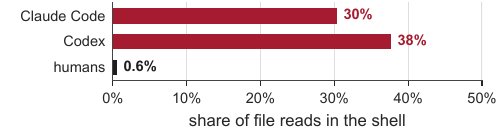}}
    \par\smallskip
    \subcaptionbox{\texttt{find}, \texttt{grep}, file-listing, and \texttt{du} runs\label{fig:storage-b}}{\includegraphics{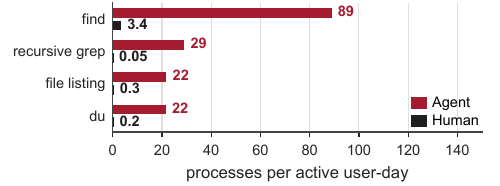}}
    \par\smallskip
    \subcaptionbox{Scans that reach far\label{fig:storage-c}}{\includegraphics{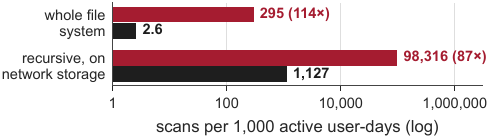}}
    \par\vspace{-0.6em}
    \caption{Agents read files in pieces, search trees repeatedly, and scan whole shared file systems. (a)~Share of shell file reads that read a line range. (b)~Scan processes per active user-day. (c)~Whole-system and network-storage scans per 1,000 active user-days, on a log scale.}
    \label{fig:storage}
\end{figure}

\noindent\textbf{Agents read files in small pieces.} Because an agent reads everything its commands print, it saves context by reading files in small pieces (\autoref{fig:storage-a}): 30\% of Claude Code's shell file reads and 38\% of Codex's select a line range, compared with 0.6\% for humans. As a result, agents read each file 1.63$\times$ as often as whole-file reads would. For the same reason, agents truncate command output with \texttt{head} or \texttt{tail}: Claude Code truncates 37\% of its commands and Codex 23\%, compared with 1.9\% for humans.

\begin{figure}[t]
    \centering
    \subcaptionbox{File scans\label{fig:scan-wait-a}}{\includegraphics{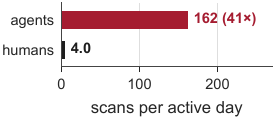}}%
    \hfill
    \subcaptionbox{I/O wait\label{fig:scan-wait-b}}{\includegraphics{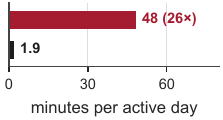}}
    \par\vspace{-0.6em}
    \caption{Agents run 41$\times$ as many file scans as humans and spend 26$\times$ as long in I/O wait. (a)~\texttt{find}, \texttt{du}, file-listing, and recursive \texttt{grep} processes per active user-day. (b)~Minutes per active user-day blocked on I/O in the D-state, excluding processes blocked for an hour or more.}
    \label{fig:scan-wait}
\end{figure}

\noindent\textbf{Agents rescan directory trees.} Without an index of the code base, an agent searches directory trees repeatedly with \texttt{find}, \texttt{du}, file listings, and recursive \texttt{grep} (\autoref{fig:storage-b}). Per active user-day, agents run 41$\times$ as many of these file scans as humans and spend 26$\times$ as long in I/O wait (\autoref{fig:scan-wait}). They also scan the whole file system 114$\times$ as often as humans and search network storage recursively 87$\times$ as often (\autoref{fig:storage-c}). Each scan reads every target file's metadata, turning one command into many requests to the shared metadata servers. Bursts of metadata requests and the lower bandwidth of network storage raise I/O wait. A process in this wait (D-state) cannot be interrupted or killed, so its resources cannot be reclaimed until the I/O completes.

\tax{Agents rescan shared storage. An agent keeps no index of the files it works on and reads files in small pieces to save context, so it walks directory trees and rereads files again and again. On a shared file system, this traffic loads the metadata service that all users depend on and keeps the agent's processes waiting on I/O far longer than humans' processes.}\label{tax:storage}

\begin{figure}[t]
    \centering
    \includegraphics{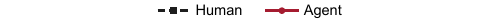}
    \par
    \subcaptionbox{DRAM\label{fig:sizing-a}}{\includegraphics{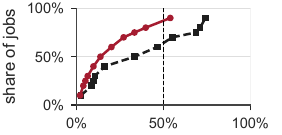}}%
    \hfill
    \subcaptionbox{CPU\label{fig:sizing-b}}{\includegraphics{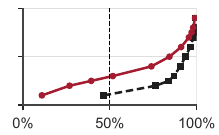}}
    \par\smallskip
    \subcaptionbox{Time limit\label{fig:sizing-c}}{\includegraphics{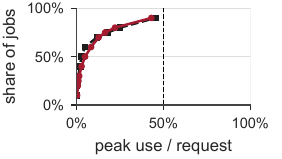}}%
    \hfill
    \subcaptionbox{GPU\label{fig:sizing-d}}{\includegraphics{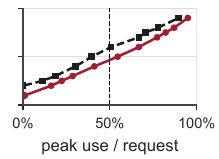}}
    \par\vspace{-0.6em}
    \caption{Agent jobs, like humans' jobs, ask for more than they use, and they use less of their requested DRAM and CPU.}
    \label{fig:sizing}
    \vspace{-1em}
\end{figure}

\begin{figure}[t]
    \centering
    \includegraphics[width=\columnwidth]{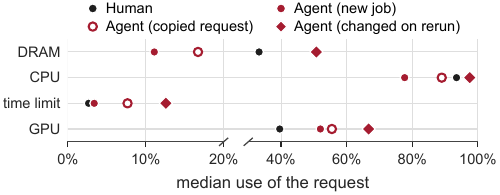}
    \par\vspace{-0.6em}
    \caption{An agent's jobs use their request best when the agent changes the user's request on a rerun and worst when it creates one for a new job. Markers give the median use of each resource over its request.}
    \label{fig:sizing-user}
\end{figure}

\subsection{Compute Nodes}
\label{sec:tax-compute}

\noindent\textbf{Agent jobs use less of their requested DRAM and CPU.} We expected agents to size compute jobs more accurately than humans. However, over all jobs of the 26~days, the median agent job peaks at only 13.7\% of its requested DRAM, compared with 33.3\% for humans' jobs, and at 84\% of its requested CPU, compared with 93\%. In contrast, agent jobs reach a higher median use of their GPU, 55\% against 40\%, and of their time limit, 4.9\% against 2.7\%, as shown in \autoref{fig:sizing}.

\noindent\textbf{Agents size jobs well only from an earlier run.} Compared with the same users' own jobs, agent jobs ask for about the same CPU and DRAM: 34\% of agent submissions request the exact same CPU, DRAM, GPU, and time limit as an earlier job that the user submitted without an agent. In contrast, agents request shorter wall-clock time limits, 3~hours against 8~hours for the median user. Moreover, 13\% of agent submissions rerun a prior user job with the same batch script. However, the agent keeps the user's last request in only half of these reruns, against 86\% when the user reruns the job.

The use of a job's request depends on where the request comes from, as \autoref{fig:sizing-user} shows. When the agent changes the request of a job that the user ran before, the median job uses 51\% of its requested DRAM, compared with 17\% when the agent copies the user's request and 33\% for humans' jobs. The same holds for CPU, GPU, and the time limit. In contrast, when the agent creates a request for a job that the user never ran, the median job uses only 11\% of its DRAM. Because these new jobs make up 66\% of agent jobs, they explain most of the low use across all agent jobs reported above. Thus, an agent sizes a job well when it can start from the user's earlier run and oversizes most for a new job.

\tax{Agents reserve resources that their jobs do not use. When an agent writes the request for a new job, it has no earlier run that shows what the job needs, so it asks for far more than the job uses, a larger overestimate than humans make. A shared system reserves the whole request for the job, so the unused part sits idle and no other user can use it.}


\begin{figure}[t]
    \centering
    \includegraphics[width=\columnwidth]{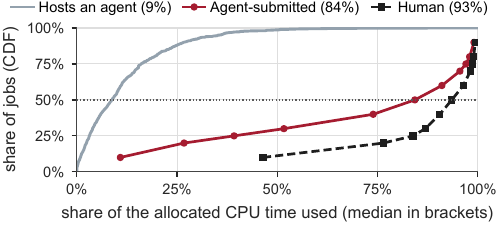}
    \caption{A job that hosts an agent leaves most of its reservation idle. The curves compare allocated CPU time used across jobs that host an agent, agent-submitted jobs, and humans' jobs.}
    \label{fig:hosted}
\end{figure}

\noindent\textbf{Jobs that host an agent leave most of their reservation idle.} Several clusters now require an agent to run inside a compute job~\cite{duke2026agents,usc2026agents,yale2026agents,tacc2026conduct,ttu2026agents,clemson2026agents}. Such a job must reserve enough cores and DRAM for the agent's heaviest step, so its reservation is overprovisioned by design, and a site must pack these jobs aggressively to keep the cost low. In our traces, the median job that hosts an agent used only 9\% of its reserved CPU, compared with 93\% for humans' jobs and 84\% for agent-submitted jobs, as shown in \autoref{fig:hosted}. The reservation sits idle while the agent waits on the model or the user, and stays reserved until the job ends.

\begin{figure}[t]
    \centering
    \includegraphics[width=\columnwidth]{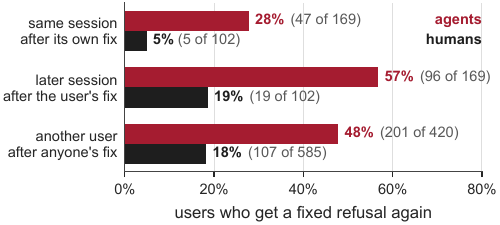}
    \caption{Agents repeat a fixed refusal at every level, more often than humans.}
    \label{fig:rules}
    \par\vspace{1em}
\end{figure}

\subsection{Memory Across Sessions}
\label{sec:amnesia-tax}

\noindent\textbf{Agents repeat refusals that were already fixed.} Agents repeat a Slurm refusal, that is, a job submission that Slurm rejects, after it has been fixed. They repeat it in the same session, in a later session, and across users, as \autoref{fig:rules} shows. In 26~days, refusals for the QOS limit and the partition policy hit 41\% and 39\% of Claude Code's submitters, compared with 7\% of human submitters. Among users with a fix, 28\% of agent users hit the same refusal again in the same session, against 5\% of humans. In a later session, 57\% of agent users with a fix hit it again, against 19\% of humans. Across users, 48\% of agent submitters got a refusal that another user had already fixed, against 18\% of humans. In particular, 60\% of users whose agents fixed a partition-policy refusal hit it again in a later session.

\noindent\textbf{Memory files rarely carry the fix.} Across sessions, 62\% of repeated Slurm refusals occur even when the user's workspace contains agent memory files. When we inspect the earlier writes to those files, only 18\% of recurring refusals had a matching rule recorded. Moreover, 65\% of those writes went to files that do not load in the next session, most often the memory of another project or folder. Even within the same session, 21\% of sessions that fixed a \texttt{python} environment or path error repeat the mistake.

\tax{Agents repeat failures that were already fixed. An agent carries knowledge across sessions only in files that it chooses to write and that load only in their own scope, so a fix is often not recorded or not loaded in the next session, and it never reaches other users.}
\section{Toward Agent-Aware Shared Systems}
\label{sec:system-implication}

\begin{figure}[t]
    \centering
    \includegraphics[width=\columnwidth]{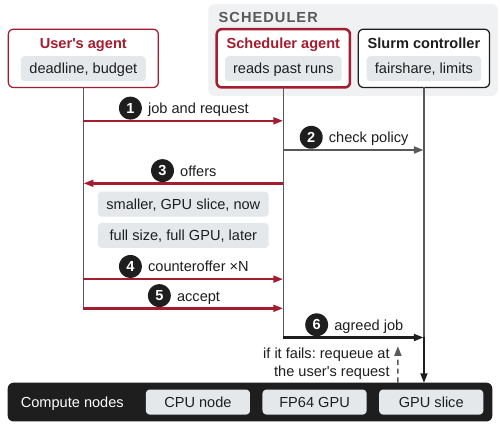}
    \caption{The user's agent and the cluster's scheduler agent negotiate each job. \stepnum{1}~The user's agent sends the job and its request. \stepnum{2}~The scheduler agent builds offers from past runs and checks them against the controller's policy. \stepnum{3}~It sends offers, \stepnum{4}~the user's agent may counter, and \stepnum{5}~it accepts the offer that fits the user's deadline and budget. \stepnum{6}~The agreed job runs, and a rejected job that fails is requeued at the user's request.}
    \label{fig:design-sizing}
\end{figure}

The taxes of \S\ref{sec:agent-tax} come from how agents work and from interfaces built for a human at a terminal, whose slower pace kept repeated calls cheap. Two properties of an agent are new. First, it cannot see what the system knows because it runs each step in a new process, sees output only when a call ends, and lacks earlier conversations. Second, it can reply to messages at once, at any hour, for every event, whereas a human would not read every job event or answer every prompt. Thus, a shared system can send an agent messages that it would not send to a human, such as the job negotiation in \autoref{fig:design-sizing}.

\noindent\textbf{From passive to active scheduler.} Today's scheduler is passive, accepting, modifying, or refusing one-shot requests and answering queries without starting an exchange. The scheduler holds cluster state, policy, and workload history, while the agent holds the user's goal, deadline, budget, and workloads. Because this information is split across both sides, neither can choose an efficient job configuration alone. \S\ref{sec:tax-compute} shows that a user's agent over-provisions the jobs it sizes without history. In contrast, a passive scheduler can only reject invalid jobs or enforce static defaults without knowing how much the user could trade runtime or resources for an earlier start. An active scheduler replaces these blind one-shot submissions with a short negotiation. The scheduler proposes feasible allocations sized from past runs, and the user's agent weighs runtime, resource shape, and queue wait against the user's deadline.

\noindent\textbf{Negotiate the job.} Before and during a job, the scheduler agent offers a size, hardware, and start window based on past runs, and the user's agent accepts or counters given the user's deadline and budget, as \autoref{fig:design-sizing} shows. Offers use structured fields for resources, hardware, start window, and priority cost, so the scheduler treats a reply as data to check, not as instructions to follow, which limits prompt injection. Prior sizing systems predict needs from history~\cite{smith1998predicting,tsafrir2007backfilling} and Slurm's \texttt{job\_submit} plugin modifies or rejects submissions~\cite{slurm2026jobsubmit}, yet none negotiates.

Negotiation can also catch hardware mismatches that a user's agent overlooks. Workloads need different hardware: scientific simulations need high FP64 throughput, whereas machine learning scripts rely on low-precision tensor cores. A user's agent unfamiliar with the site's hardware may request an ill-suited GPU. By comparing the workload with hardware profiles, the scheduler agent can flag the mismatch and offer a better-suited GPU.

\noindent\textbf{Explain the refusal.} When the scheduler refuses a job and later accepts a fixed version, the user's harness writes a lesson: the rule, the fix, and the two submissions as evidence. The user approves it for the user scope, and it moves to a wider scope, the lab or the cluster, only after that scope's owner approves it like a pull request. On the next refusal, the scheduler returns the approved fix when the agent needs it instead of relying on a memory file that may not load. Agent memory systems let the model choose what to store~\cite{packer2023memgpt,shinn2023reflexion}, and shared memory can be poisoned~\cite{chen2024agentpoison}, so a shared lesson needs an owner. If owners approve every fix the scheduler accepted and agents follow the lessons they receive, the numbers from \S\ref{sec:amnesia-tax} show that per-user lessons would stop up to 67\% of repeat failures, lab lessons up to 79\%, and cluster lessons up to 99\%. Cluster lessons, however, hold only for the 81\% of repeat failures that cluster-wide rules cause.

\noindent\textbf{Generalizability.} The idea of having an agent speaking on behalf of the scheduler is not specific to Slurm. Any shared control plane that answers queries and refuses work, such as the Kubernetes API server, can also have an agent negotiate resources on its behalf. The negotiation can run over existing agent protocols, such as A2A~\cite{a2a2026spec} and MCP~\cite{mcp2026spec}.

\noindent\textbf{Open research questions.} Negotiations and lessons turn one-shot requests and refusals into exchanges between two agents. The first two questions below concern each exchange, the next two concern its parties, and the last concerns its evaluation.

\noindent\emph{Efficient negotiation.} Each round of an exchange costs time, tokens, and controller work. The job does not enter the queue until the agents agree. Each additional negotiation turn increases the cost for both users and scheduler. Moreover, the scheduler may need to read the cluster-wide job state often to be able to shape its offers; \S\ref{sec:tax-scheduler} shows that such reads hold the controller's read lock and delay every user's submissions. Poorly bounded negotiation therefore risks adding both queue delay and lock contention. At the same time, many offers may not require a scheduler agent at all. In our traces, 34\% of agent submissions repeat the exact request of the user's earlier job and need little negotiation.

\noindent\emph{Offer shaping.} An offer helps only if its size is close to what the job needs. History helps when the user ran the job before, but 66\% of agent jobs are new jobs that the user never ran, and these use the compute resources poorly, as \S\ref{sec:tax-compute} shows. For such a job, the scheduler agent must find runs that resemble it. Nearest neighbors in an embedding of the job request might not be enough. The scheduler agent is blind to the underlying workload. As a result, small changes to inputs or parameters remain invisible even when they might drastically alter resource consumption. Moreover, a smaller offer that fails costs a rerun.

\noindent\emph{Trust between agents.} The scheduler agent and the users' agents act for different parties, so neither can accept the other's claims unchecked. A user's agent gains from understating its request, because backfilling starts a small job early in a gap of the schedule, and an agreed smaller job that fails is requeued at the user's original request. Thus, understating costs nothing unless a failed smaller run counts against the requester's fairshare, the scheduling priority that drops as a user consumes more. A user's agent can also overstate its deadline, and text in the negotiation that the scheduler agent reads, such as job names and error messages, can carry indirect prompt injection. Conversely, in a simulated market, every tested model favored the first proposal it received~\cite{bansal2025magentic}, so a scheduler agent that serves the cluster's goals can anchor the user's agent with its first offer. In the design, the controller's policy checks every offer, an offer can state the past runs it comes from, and a shared lesson needs its owner's approval because shared memory can be poisoned. Mechanism design studies protocols in which no participant gains by misreporting~\cite{nisan2001amd}, and Dominant Resource Fairness has this property for several resource types~\cite{ghodsi2011drf}, but both assume that each participant knows its true demand. An agent that writes a new job does not, so how to make an honest request its best strategy remains open.

\noindent\emph{Privacy.} The scheduler agent reads the job scripts, resource use, refusals, and lessons of every user. Slurm's \texttt{PrivateData} option hides other users' jobs, but a model that holds others' history in its context can leak it. A user's agent could ask whether any user has run a given experiment, or infer it from an offer with similar runs, and indirect prompt injection can make an LLM-integrated application leak the data it holds~\cite{abdelnabi2023injection}. A lesson drafted from one user's job can carry that user's paths and project names into the lab or cluster scope. Even a scheduler agent restricted to aggregate cluster state can leak information, because a rare job can still identify its user. 

\noindent\emph{Evaluation.} Agents will adapt to a scheduler that answers them, and their models and harnesses change between releases. Thus, a trace replay of the scheduler can go stale quickly, while a production trial risks users' jobs. Agent benchmarks run each task in an isolated container~\cite{jimenez2024swebench,merrill2026terminalbench}. However, evaluating such a scheduler needs many live agents and replayed workloads on an emulated cluster. Live agents cost tokens and vary between runs, so there is a need for repetition as well. The evaluation should not only measure utilization, since the performance of the scheduler depends on multiple metrics: cluster utilization, time until a user gets a result, fairness, token cost, and controller load. Finally, the cluster needs a log of the scheduler agent outputs. Building such a testbed remains an open problem.
\section{Discussion}
\label{sec:discussion}
\noindent\textbf{Beyond HPC.} Most behaviors we measure are not specific to HPC. An agent holds idle session DRAM, starts login shells, scans directory trees, and forgets fixes in the same way on a laptop, a shared cloud VM, or a cluster. The difference is how the costs are paid. On a laptop the owner pays in local DRAM, CPU, and battery, whereas on a shared system those habits load control planes, metadata servers, and login nodes that others depend on. Shared development servers, cloud development environments, and CI runners
share these components, leaving open how large the agent tax grows on those systems.

\noindent\textbf{A moving target.} During our 26-day window, Claude Code moved from version 2.1.282 to 2.1.325, and later releases address part of the DRAM growth we observed~\cite{anthropic2026changelog}. The models behind the harnesses also change. Agent adoption is growing as well. From late June to November, the weekly share of login-node users running an agent rose from 23\% to 30\%, while agents' share of GPU-hours jumped from 9\% to 41\% in our window. New patterns also emerge, as \S\ref{sec:agent-characteristics} shows agents launching other agents inside compute jobs. Thus, our absolute numbers will age. Implementation overheads, such as DRAM growth and snapshot timeouts, may shrink as harnesses improve, whereas interface overheads, such as polling and repeated scans, persist until interfaces change. Measuring agents must therefore be continuous, so we run our telemetry as a live dashboard for operators, though how to track evolving harness behavior and nested workflows over time remains open.

\noindent\textbf{}

\section{Related Work}
\label{sec:related-work}
\noindent\textbf{Studies of coding agents.} Benchmarks measure task success on GitHub issues in SWE-bench~\cite{jimenez2024swebench} and on command-line tasks in Terminal-Bench~\cite{merrill2026terminalbench}, and SWE-agent~\cite{yang2024sweagent}, OpenHands~\cite{wang2025openhands}, and Agentless~\cite{xia2025agentless} design agent interfaces, platforms, and pipelines to raise that success. Token studies urge reporting cost with accuracy~\cite{kapoor2025agentsmatter} and measure how many tokens agentic tasks spend~\cite{salim2026tokenomics,bai2026tokens}, while productivity studies report both faster and slower developers with AI assistants~\cite{peng2023copilot,cui2026genai,becker2025metr}. Workload studies characterize model serving~\cite{zhu2026tracelab,liu2026copilottraces}, serving- and tool-side execution~\cite{yuan2026agenticworkload}, tool CPU latency~\cite{raj2025cpuagentic}, and datacenter resources and energy~\cite{kim2026dynamicreasoning}. These studies evaluate what an agent achieves or what it costs the model provider and its own host, whereas we measure what its tool calls cost a shared cluster and its other users.

\noindent\textbf{HPC workload characterization.} HPC and GPU trace studies characterize job sizes, runtimes, queueing, resource use, and failures~\cite{patel2020jobchar,amvrosiadis2018diversity,rodrigo2018nersc,jeon2019philly,hu2021helios,weng2022mlaas,hu2024acme}, users' inaccurate runtime estimates~\cite{mualem2001backfilling,tsafrir2007backfilling}, and unused job memory~\cite{panwar2019memory}. For Slurm~\cite{yoo2003slurm}, prior work measures controller RPC load per user when dispatching small Nextflow tasks~\cite{mu2026nextflow}. Parallel file-system studies measure server-side I/O~\cite{paul2020lustre}, file sharing~\cite{patel2020iofiles}, and QoS for metadata-heavy jobs~\cite{macedo2023padll}, and a Summit study found that human users game policies and use login nodes for compute~\cite{wilkinson2022summitlogin}. However, none of these studies separates agents from humans. We trace every login-node process and compare agents directly with humans at a terminal.

\section{Conclusion}
\label{sec:conclusion}
AI coding agents have become users of shared computer systems. On a production HPC cluster, a third of login-node users already run an agent, and agent-submitted jobs use 41\% of GPU-hours. Measured against humans at a terminal, agents add a tax on every shared component. Idle sessions hold DRAM on shared hosts, every command pays the shell's setup again, polling loads the scheduler, repeated scans load shared storage, jobs reserve more than they use, and fixed mistakes repeat. This tax comes from how agents work and from interfaces built for a human's pace, so it is not specific to HPC, and much of it persists until those interfaces change. Because an agent replies to structured messages at once, a shared system can talk to it instead of only answering its queries. We outline a scheduler agent that negotiates each job's size with the user's agent and explains refusals with owner-approved fixes. The efficiency, offer shaping, trust, privacy, and evaluation of these exchanges remain open questions.

\bibliographystyle{plain}
\bibliography{references}

@article{ali2025agentic,
  author  = {Ali, Mohamad Abou and Dornaika, Fadi},
  title   = {Agentic AI: A Comprehensive Survey of Architectures, Applications, and Future Directions},
  journal = {Artificial Intelligence Review},
  year    = {2025},
  doi     = {10.1007/s10462-025-11422-4}
}

@misc{duke2026agents,
  author = {{Duke Research Computing}},
  title = {Access via {AI} Agents -- {Duke} Compute Cluster},
  howpublished = {\url{https://dcc.duke.edu/dcc/ai-access/}},
  year = {2026},
  note = {Accessed December 2026}
}

@misc{usc2026agents,
  author = {{USC Center for Advanced Research Computing}},
  title = {{AI} Coding Agents},
  howpublished = {\url{https://www.carc.usc.edu/user-guides/ai-computing/ai-coding-agents}},
  year = {2026},
  note = {Accessed December 2026}
}

@misc{yale2026agents,
  author = {{Yale Center for Research Computing}},
  title = {{AI} Coding Tools: Overview},
  howpublished = {\url{https://docs.ycrc.yale.edu/ai/aicodingtools}},
  year = {2026},
  note = {Accessed December 2026}
}

@misc{tacc2026conduct,
  author = {{Texas Advanced Computing Center}},
  title = {{TACC} Good Conduct Guide: {AI} Tools on {TACC} Resources},
  howpublished = {\url{https://docs.tacc.utexas.edu/basics/conduct/}},
  year = {2026},
  note = {Accessed December 2026}
}

@misc{ttu2026agents,
  author = {{Texas Tech University High Performance Computing Center}},
  title = {Running {AI} Coding Agents on the {HPCC} Cluster},
  howpublished = {\url{https://www.depts.ttu.edu/hpcc/userguides/hpcc_ai_code_agents.php}},
  year = {2026},
  note = {Accessed December 2026}
}

@misc{clemson2026agents,
  author = {{Clemson University Research Computing and Data}},
  title = {{AI} Code Assistants on {Palmetto}},
  howpublished = {\url{https://docs.rcd.clemson.edu/palmetto/ai_code_assistants/}},
  year = {2026},
  note = {Accessed December 2026}
}

@misc{slurm2026squeue,
  author = {{SchedMD}},
  title = {squeue(1) Manual Page, {Slurm} Workload Manager Version 26.11},
  howpublished = {\url{https://slurm.schedmd.com/squeue.html}},
  year = {2026},
  note = {Accessed December 2026}
}

@misc{claudecode2026tools,
  author = {{Anthropic}},
  title = {Tools Reference: {Bash} Tool Behavior -- {Claude Code} Documentation},
  howpublished = {\url{https://code.claude.com/docs/en/tools-reference}},
  year = {2026},
  note = {Accessed December 2026}
}

@misc{codex2026exec,
  author = {{OpenAI}},
  title = {Non-interactive Mode -- {Codex} Documentation},
  howpublished = {\url{https://learn.chatgpt.com/docs/non-interactive-mode}},
  year = {2026},
  note = {Accessed December 2026}
}

@misc{packer2023memgpt,
  title = {{MemGPT}: Towards {LLMs} as Operating Systems},
  author = {Packer, Charles and Wooders, Sarah and Lin, Kevin and Fang, Vivian and Patil, Shishir G. and Stoica, Ion and Gonzalez, Joseph E.},
  year = {2023},
  eprint = {2310.08560},
  archivePrefix = {arXiv},
  primaryClass = {cs.AI},
  howpublished = {arXiv:2310.08560}
}

@inproceedings{shinn2023reflexion,
  title = {Reflexion: Language Agents with Verbal Reinforcement Learning},
  author = {Shinn, Noah and Cassano, Federico and Gopinath, Ashwin and Narasimhan, Karthik and Yao, Shunyu},
  booktitle = {Advances in Neural Information Processing Systems 36 (NeurIPS 2023)},
  pages = {8634--8652},
  year = {2023},
  doi = {10.52202/075280-0377}
}

@inproceedings{jimenez2024swebench,
  title = {{SWE-bench}: Can Language Models Resolve Real-World {GitHub} Issues?},
  author = {Jimenez, Carlos E. and Yang, John and Wettig, Alexander and Yao, Shunyu and Pei, Kexin and Press, Ofir and Narasimhan, Karthik},
  booktitle = {International Conference on Learning Representations (ICLR)},
  year = {2024}
}

@inproceedings{yang2024sweagent,
  title = {{SWE-agent}: Agent-Computer Interfaces Enable Automated Software Engineering},
  author = {Yang, John and Jimenez, Carlos E. and Wettig, Alexander and Lieret, Kilian and Yao, Shunyu and Narasimhan, Karthik and Press, Ofir},
  booktitle = {Advances in Neural Information Processing Systems 37 (NeurIPS 2024)},
  pages = {50528--50652},
  year = {2024},
  doi = {10.52202/079017-1601}
}

@inproceedings{wang2025openhands,
  title = {{OpenHands}: An Open Platform for {AI} Software Developers as Generalist Agents},
  author = {Wang, Xingyao and Li, Boxuan and Song, Yufan and Xu, Frank F. and Tang, Xiangru and Zhuge, Mingchen and Pan, Jiayi and Song, Yueqi and Li, Bowen and Singh, Jaskirat and Tran, Hoang H. and Li, Fuqiang and Ma, Ren and Zheng, Mingzhang and Qian, Bill and Shao, Yanjun and Muennighoff, Niklas and Zhang, Yizhe and Hui, Binyuan and Lin, Junyang and Brennan, Robert and Peng, Hao and Ji, Heng and Neubig, Graham},
  booktitle = {International Conference on Learning Representations (ICLR)},
  year = {2025}
}

@inproceedings{merrill2026terminalbench,
  title = {{Terminal-Bench}: Benchmarking Agents on Hard, Realistic Tasks in Command Line Interfaces},
  author = {Merrill, Mike A. and Shaw, Alexander G. and Carlini, Nicholas and Li, Boxuan and Raj, Harsh and others},
  booktitle = {International Conference on Learning Representations (ICLR)},
  year = {2026}
}

@article{xia2025agentless,
  title = {Demystifying {LLM}-Based Software Engineering Agents},
  author = {Xia, Chunqiu Steven and Deng, Yinlin and Dunn, Soren and Zhang, Lingming},
  journal = {Proceedings of the ACM on Software Engineering},
  volume = {2},
  number = {FSE},
  pages = {801--824},
  year = {2025},
  doi = {10.1145/3715754}
}

@article{kapoor2025agentsmatter,
  title = {{AI} Agents That Matter},
  author = {Kapoor, Sayash and Stroebl, Benedikt and Siegel, Zachary S. and Nadgir, Nitya and Narayanan, Arvind},
  journal = {Transactions on Machine Learning Research},
  year = {2025}
}

@misc{bai2026tokens,
  title = {How Do {AI} Agents Spend Your Money? Analyzing and Predicting Token Consumption in Agentic Coding Tasks},
  author = {Bai, Longju and Huang, Zhemin and Wang, Xingyao and Sun, Jiao and Mihalcea, Rada and Brynjolfsson, Erik and Pentland, Alex and Pei, Jiaxin},
  year = {2026},
  eprint = {2604.22750},
  archivePrefix = {arXiv},
  howpublished = {arXiv:2604.22750}
}

@misc{salim2026tokenomics,
  title = {Tokenomics: Quantifying Where Tokens Are Used in Agentic Software Engineering},
  author = {Salim, Mohamad and Latendresse, Jasmine and Khatoonabadi, SayedHassan and Shihab, Emad},
  year = {2026},
  eprint = {2601.14470},
  archivePrefix = {arXiv},
  howpublished = {arXiv:2601.14470}
}

@misc{peng2023copilot,
  title = {The Impact of {AI} on Developer Productivity: Evidence from {GitHub} {Copilot}},
  author = {Peng, Sida and Kalliamvakou, Eirini and Cihon, Peter and Demirer, Mert},
  year = {2023},
  eprint = {2302.06590},
  archivePrefix = {arXiv},
  howpublished = {arXiv:2302.06590}
}

@article{cui2026genai,
  title = {The Effects of Generative {AI} on High-Skilled Work: Evidence from Three Field Experiments with Software Developers},
  author = {Cui, Kevin Zheyuan and Demirer, Mert and Jaffe, Sonia and Musolff, Leon and Peng, Sida and Salz, Tobias},
  journal = {Management Science},
  volume = {72},
  number = {11},
  pages = {9408--9420},
  year = {2026},
  doi = {10.1287/mnsc.2025.00535}
}

@misc{becker2025metr,
  title = {Measuring the Impact of Early-2025 {AI} on Experienced Open-Source Developer Productivity},
  author = {Becker, Joel and Rush, Nate and Barnes, Elizabeth and Rein, David},
  year = {2025},
  eprint = {2507.09089},
  archivePrefix = {arXiv},
  howpublished = {arXiv:2507.09089}
}

@misc{liu2026copilottraces,
  title = {Agentic Coding in the Wild: Characterizing {GitHub} {Copilot} Traces at Production Scale},
  author = {Liu, Banruo and Qiu, Haoran and Goiri, {\'I}{\~n}igo and Fonseca, Rodrigo and Bianchini, Ricardo and Choukse, Esha},
  year = {2026},
  eprint = {2608.00101},
  archivePrefix = {arXiv},
  howpublished = {arXiv:2608.00101}
}

@misc{zhu2026tracelab,
  title = {{TraceLab}: Characterizing Coding Agent Workloads for {LLM} Serving},
  author = {Zhu, Kan and Jacob, Mathew and Ma, Chenxi and Pan, Yi and Wang, Stephanie and Krishnamurthy, Arvind and Kasikci, Baris},
  year = {2026},
  eprint = {2606.30560},
  archivePrefix = {arXiv},
  howpublished = {arXiv:2606.30560}
}

@inproceedings{yuan2026agenticworkload,
  title = {Agentic {AI} Workload Characterization},
  author = {Yuan, Yichao and Nayak, Ankita and Kundu, Souvik and Talati, Nishil},
  booktitle = {IEEE International Symposium on Workload Characterization (IISWC)},
  pages = {377--391},
  year = {2026},
  doi = {10.1109/iiswc71020.2026.00041}
}

@misc{raj2025cpuagentic,
  title = {Towards Understanding, Analyzing, and Optimizing Agentic {AI} Execution: A {CPU}-Centric Perspective},
  author = {Raj, Ritik and Kundu, Souvik and Vohra, Ishita and Wang, Hong and Krishna, Tushar},
  year = {2025},
  eprint = {2511.00739},
  archivePrefix = {arXiv},
  howpublished = {arXiv:2511.00739}
}

@inproceedings{kim2026dynamicreasoning,
  title = {The Cost of Dynamic Reasoning: Demystifying {AI} Agents and Test-Time Scaling from an {AI} Infrastructure Perspective},
  author = {Kim, Jiin and Shin, Byeongjun and Chung, Jinha and Rhu, Minsoo},
  booktitle = {IEEE International Symposium on High Performance Computer Architecture (HPCA)},
  pages = {1--16},
  year = {2026},
  doi = {10.1109/hpca68181.2026.11408569}
}

@inproceedings{patel2020jobchar,
  title = {Job Characteristics on Large-Scale Systems: Long-Term Analysis, Quantification, and Implications},
  author = {Patel, Tirthak and Liu, Zhengchun and Kettimuthu, Raj and Rich, Paul and Allcock, William and Tiwari, Devesh},
  booktitle = {SC20: International Conference for High Performance Computing, Networking, Storage and Analysis},
  pages = {1--17},
  year = {2020},
  doi = {10.1109/SC41405.2020.00088}
}

@inproceedings{amvrosiadis2018diversity,
  title = {On the Diversity of Cluster Workloads and Its Impact on Research Results},
  author = {Amvrosiadis, George and Park, Jun Woo and Ganger, Gregory R. and Gibson, Garth A. and Baseman, Elisabeth and DeBardeleben, Nathan},
  booktitle = {2018 USENIX Annual Technical Conference (USENIX ATC 18)},
  pages = {533--546},
  year = {2018}
}

@inproceedings{jeon2019philly,
  title = {Analysis of Large-Scale Multi-Tenant {GPU} Clusters for {DNN} Training Workloads},
  author = {Jeon, Myeongjae and Venkataraman, Shivaram and Phanishayee, Amar and Qian, Junjie and Xiao, Wencong and Yang, Fan},
  booktitle = {2019 USENIX Annual Technical Conference (USENIX ATC 19)},
  pages = {947--960},
  year = {2019}
}

@inproceedings{hu2021helios,
  title = {Characterization and Prediction of Deep Learning Workloads in Large-Scale {GPU} Datacenters},
  author = {Hu, Qinghao and Sun, Peng and Yan, Shengen and Wen, Yonggang and Zhang, Tianwei},
  booktitle = {Proceedings of the International Conference for High Performance Computing, Networking, Storage and Analysis (SC '21)},
  pages = {1--15},
  year = {2021},
  doi = {10.1145/3458817.3476223}
}

@inproceedings{weng2022mlaas,
  title = {{MLaaS} in the Wild: Workload Analysis and Scheduling in Large-Scale Heterogeneous {GPU} Clusters},
  author = {Weng, Qizhen and Xiao, Wencong and Yu, Yinghao and Wang, Wei and Wang, Cheng and He, Jian and Li, Yong and Zhang, Liping and Lin, Wei and Ding, Yu},
  booktitle = {19th USENIX Symposium on Networked Systems Design and Implementation (NSDI 22)},
  pages = {945--960},
  year = {2022}
}

@inproceedings{hu2024acme,
  title = {Characterization of Large Language Model Development in the Datacenter},
  author = {Hu, Qinghao and Ye, Zhisheng and Wang, Zerui and Wang, Guoteng and Zhang, Meng and Chen, Qiaoling and Sun, Peng and Lin, Dahua and Wang, Xiaolin and Luo, Yingwei and Wen, Yonggang and Zhang, Tianwei},
  booktitle = {21st USENIX Symposium on Networked Systems Design and Implementation (NSDI 24)},
  pages = {709--729},
  year = {2024}
}

@article{mualem2001backfilling,
  title = {Utilization, Predictability, Workloads, and User Runtime Estimates in Scheduling the {IBM} {SP2} with Backfilling},
  author = {Mu'alem, A. W. and Feitelson, Dror G.},
  journal = {IEEE Transactions on Parallel and Distributed Systems},
  volume = {12},
  number = {6},
  pages = {529--543},
  year = {2001},
  doi = {10.1109/71.932708}
}

@article{tsafrir2007backfilling,
  title = {Backfilling Using System-Generated Predictions Rather than User Runtime Estimates},
  author = {Tsafrir, Dan and Etsion, Yoav and Feitelson, Dror G.},
  journal = {IEEE Transactions on Parallel and Distributed Systems},
  volume = {18},
  number = {6},
  pages = {789--803},
  year = {2007},
  doi = {10.1109/TPDS.2007.70606}
}

@article{rodrigo2018nersc,
  title = {Towards Understanding {HPC} Users and Systems: A {NERSC} Case Study},
  author = {Rodrigo, Gonzalo P. and {\"O}stberg, P.-O. and Elmroth, Erik and Antypas, Katie and Gerber, Richard and Ramakrishnan, Lavanya},
  journal = {Journal of Parallel and Distributed Computing},
  volume = {111},
  pages = {206--221},
  year = {2018},
  doi = {10.1016/j.jpdc.2017.09.002}
}

@inproceedings{panwar2019memory,
  title = {Quantifying Memory Underutilization in {HPC} Systems and Using It to Improve Performance via Architecture Support},
  author = {Panwar, Gagandeep and Zhang, Da and Pang, Yihan and Dahshan, Mai and DeBardeleben, Nathan and Ravindran, Binoy and Jian, Xun},
  booktitle = {Proceedings of the 52nd Annual IEEE/ACM International Symposium on Microarchitecture (MICRO-52)},
  pages = {821--835},
  year = {2019},
  doi = {10.1145/3352460.3358267}
}

@inproceedings{wilkinson2022summitlogin,
  title = {Unveiling User Behavior on {Summit} Login Nodes as a User},
  author = {Wilkinson, Sean R. and Maheshwari, Ketan and Ferreira da Silva, Rafael},
  booktitle = {Computational Science -- ICCS 2022},
  series = {Lecture Notes in Computer Science},
  publisher = {Springer},
  pages = {516--529},
  year = {2022},
  doi = {10.1007/978-3-031-08751-6_37}
}

@misc{mu2026nextflow,
  title = {Balancing Workload Performance and {Slurm} Stress: Four {Nextflow} Deployment Strategies},
  author = {Mu, Nil Tianchen and Dizon, William and Otero, Glen and Battelle, Torey},
  year = {2026},
  eprint = {2608.13824},
  archivePrefix = {arXiv},
  howpublished = {arXiv:2608.13824}
}

@incollection{yoo2003slurm,
  title = {{SLURM}: Simple {Linux} Utility for Resource Management},
  author = {Yoo, Andy B. and Jette, Morris A. and Grondona, Mark},
  booktitle = {Job Scheduling Strategies for Parallel Processing (JSSPP)},
  series = {Lecture Notes in Computer Science},
  publisher = {Springer},
  pages = {44--60},
  year = {2003},
  doi = {10.1007/10968987_3}
}

@inproceedings{macedo2023padll,
  title = {Taming Metadata-Intensive {HPC} Jobs Through Dynamic, Application-Agnostic {QoS} Control},
  author = {Macedo, Ricardo and Miranda, Mariana and Tanimura, Yusuke and Haga, Jason and Ruhela, Amit and Harrell, Stephen Lien and Evans, Richard Todd and Pereira, Jos{\'e} and Paulo, Jo{\~a}o},
  booktitle = {IEEE/ACM 23rd International Symposium on Cluster, Cloud and Internet Computing (CCGrid)},
  pages = {47--61},
  year = {2023},
  doi = {10.1109/CCGrid57682.2023.00015}
}

@inproceedings{paul2020lustre,
  title = {Understanding {HPC} Application {I/O} Behavior Using System Level Statistics},
  author = {Paul, Arnab K. and Faaland, Olaf and Moody, Adam and Gonsiorowski, Elsa and Mohror, Kathryn and Butt, Ali R.},
  booktitle = {IEEE 27th International Conference on High Performance Computing, Data, and Analytics (HiPC)},
  pages = {202--211},
  year = {2020},
  doi = {10.1109/HiPC50609.2020.00034}
}

@inproceedings{patel2020iofiles,
  title = {Uncovering Access, Reuse, and Sharing Characteristics of {I/O}-Intensive Files on Large-Scale Production {HPC} Systems},
  author = {Patel, Tirthak and Byna, Suren and Lockwood, Glenn K. and Wright, Nicholas J. and Carns, Philip and Ross, Robert and Tiwari, Devesh},
  booktitle = {18th USENIX Conference on File and Storage Technologies (FAST 20)},
  pages = {91--101},
  year = {2020}
}

@misc{slurm2026jobsubmit,
  author = {{SchedMD}},
  title = {Job Submit Plugin {API}, {Slurm} Workload Manager},
  howpublished = {\url{https://slurm.schedmd.com/job_submit_plugins.html}},
  year = {2026},
  note = {Accessed December 2026}
}

@misc{mcp2026spec,
  author = {{Model Context Protocol}},
  title = {Model Context Protocol Specification},
  howpublished = {\url{https://modelcontextprotocol.io/specification}},
  year = {2026},
  note = {Accessed December 2026}
}

@misc{anthropic2026changelog,
  author = {{Anthropic}},
  title = {{Claude Code} Changelog},
  howpublished = {\url{https://github.com/anthropics/claude-code/blob/main/CHANGELOG.md}},
  year = {2026},
  note = {Version 2.1.336: ``Fixed old tool results staying in memory after /clear, and after compaction''. Accessed December 2026}
}

@misc{lustre2026manual,author={{Lustre Project}},title={Lustre Operations Manual},howpublished={\url{https://doc.lustre.org/lustre_manual.xhtml}},year={2026},note={Secs. 12.1, 12.2, 34.6.5}}

@inproceedings{smith1998predicting, author={Smith, Warren and Foster, Ian and Taylor, Valerie}, title={Predicting Application Run Times Using Historical Information}, booktitle={JSSPP}, series={LNCS 1459}, year={1998}, doi={10.1007/BFb0053984}}

@inproceedings{chen2024agentpoison, author={Chen, Zhaorun and Xiang, Zhen and Xiao, Chaowei and Song, Dawn and Li, Bo}, title={{AgentPoison}: Red-teaming {LLM} Agents via Poisoning Memory or Knowledge Bases}, booktitle={NeurIPS}, year={2024}}

@misc{a2a2026spec,
  author = {{Linux Foundation}},
  title = {{Agent2Agent (A2A)} Protocol Specification},
  howpublished = {\url{https://a2a-protocol.org}},
  year = {2026},
  note = {Launched by Google in April 2025 and moved to the Linux Foundation in June 2025}
}

@misc{bansal2025magentic,
  author = {Bansal, Gagan and Hua, Wenyue and Huang, Zezhou and Fourney, Adam and Swearngin, Amanda and Epperson, Will and Payne, Tyler and Hofman, Jake M. and Lucier, Brendan and Singh, Chinmay and Mobius, Markus and Nambi, Akshay and Yadav, Archana and Gao, Kevin and Rothschild, David M. and Slivkins, Aleksandrs and Goldstein, Daniel G. and Mozannar, Hussein and Immorlica, Nicole and Murad, Maya and Vogel, Matthew and Kambhampati, Subbarao and Horvitz, Eric and Amershi, Saleema},
  title = {Magentic Marketplace: An Open-Source Environment for Studying Agentic Markets},
  year = {2025},
  eprint = {2510.25779},
  archivePrefix = {arXiv},
  howpublished = {arXiv:2510.25779}
}

@article{nisan2001amd,
  author = {Nisan, Noam and Ronen, Amir},
  title = {Algorithmic Mechanism Design},
  journal = {Games and Economic Behavior},
  volume = {35},
  number = {1--2},
  pages = {166--196},
  year = {2001},
  doi = {10.1006/game.1999.0790}
}

@inproceedings{abdelnabi2023injection,
  author = {Abdelnabi, Sahar and Greshake, Kai and Mishra, Shailesh and Endres, Christoph and Holz, Thorsten and Fritz, Mario},
  title = {Not What You've Signed Up For: Compromising Real-World {LLM}-Integrated Applications with Indirect Prompt Injection},
  booktitle = {Proceedings of the 16th ACM Workshop on Artificial Intelligence and Security (AISec)},
  pages = {79--90},
  year = {2023}
}

@inproceedings{ghodsi2011drf, author={Ghodsi, Ali and Zaharia, Matei and Hindman, Benjamin and Konwinski, Andy and Shenker, Scott and Stoica, Ion}, title={Dominant Resource Fairness: Fair Allocation of Multiple Resource Types}, booktitle={NSDI '11}, year={2011}}

\end{document}